\documentclass{webofc}

\usepackage[varg]{txfonts}   
\usepackage{hyperref}
\usepackage{url}
\hypersetup{colorlinks=true,citecolor=blue,urlcolor=blue,linkcolor=blue}
\usepackage{siunitx}
\usepackage{caption}
\usepackage{subcaption}
\usepackage[multiple]{footmisc}
\begin{document}
\title{Search for fractionally charged particles with the IceCube Neutrino Observatory}
%
%

\author{\firstname{Alexander} \lastname{Sandrock}\inst{1}\fnsep\thanks{\email{asandrock@uni-wuppertal.de}}
        for the IceCube collaboration\thanks{\protect{\url{https://icecube.wisc.edu}}}
}

\institute{Department of Mathematics and Natural Sciences, University of Wuppertal, Germany
          }

\abstract{
Free particles with a charge smaller than the elementary charge (fractionally
charged particles) are predicted by numerous Beyond the Standard Model theories
of physics, in particular by supersymmetric theories. We
present a search for a naturally occurring flux of particles with a charge
between $e/3$ and $2e/3$ with 12~years of data from the IceCube Neutrino
Observatory in its full detector configuration. For an isotropic flux of
fractionally charged particles in the vicinity of the detector, we set world-leading limits of
the order of \SI{e-15}{cm^{-2} s^{-1} sr^{-1}}. In addition, limits are also
determined for a flux of fractionally charged particles which is isotropic at
the surface, taking into account the absorption due to traversing the overburden
of ice above IceCube.
}
\maketitle
\textbf{Introduction.}
The IceCube Neutrino Observatory is a cubic-kilometer scale Cherenkov detector
which serves also as a detector for exotic particle searches.
The event signature expected from fractionally charged particles is a dim track,
or a very faint amount of light, in the detector. This is because the energy loss
and the Cherenkov light emission both scale with the square of the charge.
These particles have been searched for in the past, and accelerator experiments
have set limits on fractionally charged particles up to masses of $\sim \SI{100}{GeV}$
for the charges that would be observable by IceCube (e.\,g. \cite{fcp_review}). 
Underground experiments and space-based detectors have searched for these
particles and determined upper limits on a naturally occurring isotropic
flux of particles in the vicinity of the detector \cite{macro,kamiokande,%
cuore,dampe}.

\textbf{Analysis Method.}
This analysis tests both the assumption of a locally isotropic flux in the
vicinity of the detector as well as the downgoing flux expected from an
isotropic flux at the surface, taking into account absorption and energy
loss in the overburden material of IceCube. The masses investigated are
\SI{100}{GeV} and \SI{1}{TeV}, and the tested charges are $e/3, e/2, 2e/3$.
The flux is assumed to follow a power law in energy $dN/dE \propto E^{-2}$
with the spectral index as a systematic uncertainty.
An isotropic surface flux would be expected from acceleration
analogous to charged cosmic rays; an isotropic flux at the detector
occurs either in the limit of very heavy particles or is produced
by an unspecified process in its vicinity.

For this analysis, pre-cuts in global event variables from the standard
IceCube processing chain are applied to remove bright events.
Events surviving the pre-cuts are fed into a chain of machine-learning
classifiers, two boosted decision trees and a graph neural network
with an IceCube-specific architecture \cite{dynedge} as the final classifier. For
each of the three tested charges and two flux assumptions, a separate
chain of classifiers is trained.

\begin{figure}[t]
\begin{subfigure}{0.48\textwidth}
  \includegraphics[width=\textwidth]{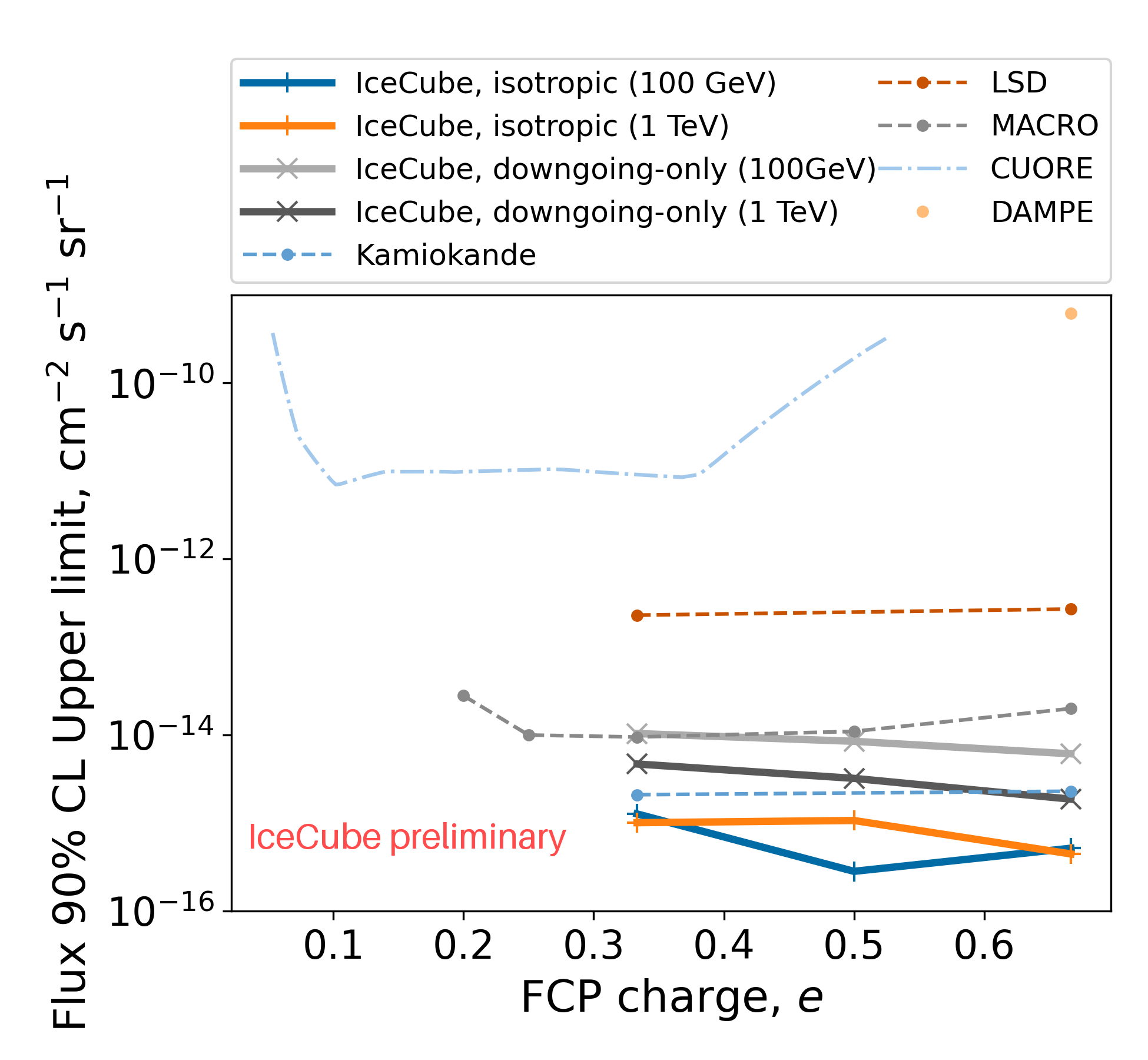}
  \caption{Limits on the isotropic flux.}
  \label{fig:result}
\end{subfigure}
\begin{subfigure}{0.48\textwidth}
  \includegraphics[width=\textwidth]{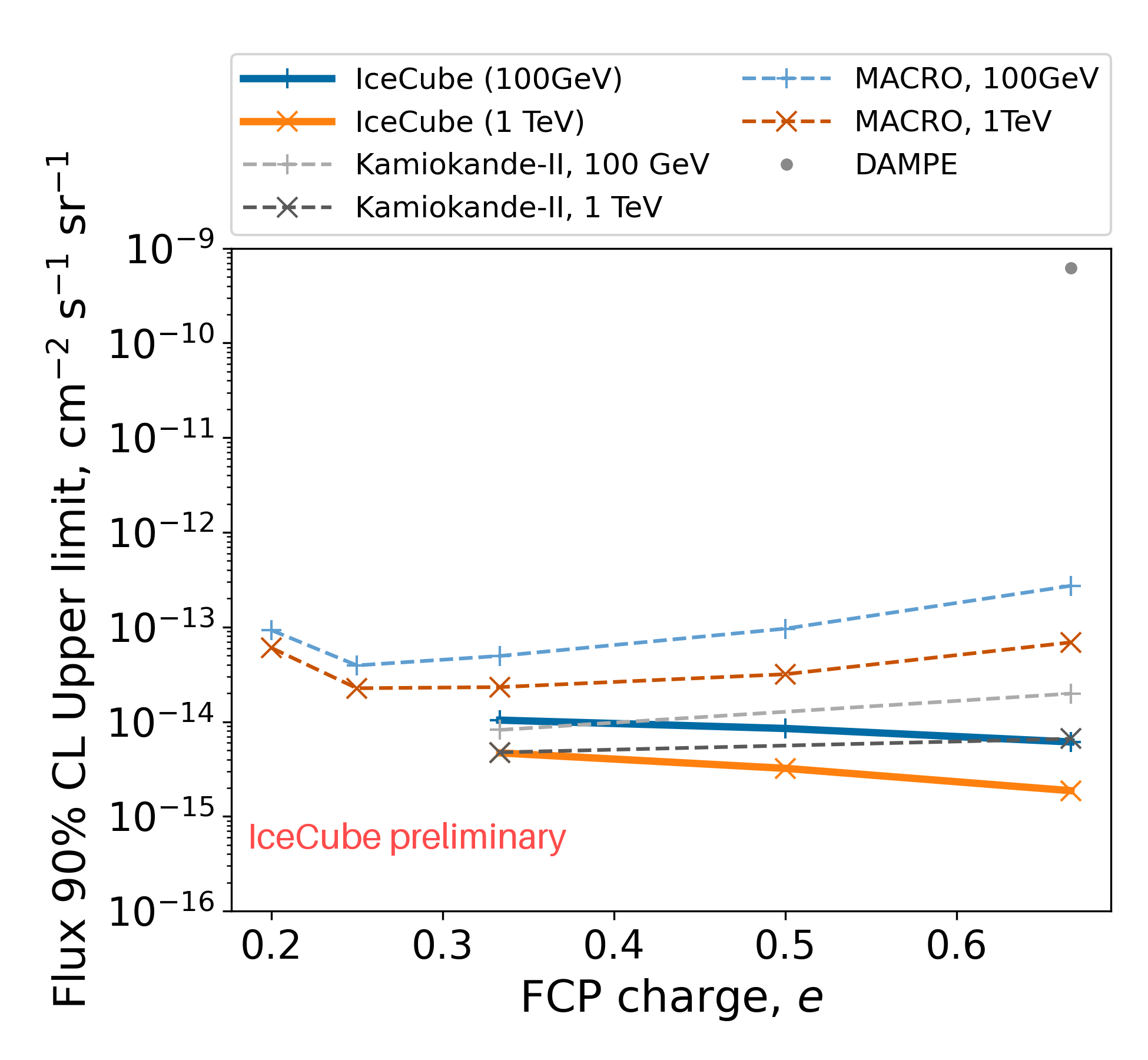}
  \caption{Limits on the downgoing flux.}
  \label{fig:result_downgoing}
\end{subfigure}
\vspace{-1em}
\caption{Comparison of the limits obtained in this analysis with limits by earlier experiments
 \cite{macro,kamiokande,cuore,dampe}.
Results by earlier experiments are approximately corrected for absorption for the downgoing flux.
Limits for IceCube, Kamiokande, LSD, and MACRO are for discrete charge values, lines are added to guide the eye.}
\vspace{-2em}
\end{figure}

\textbf{Results and Outlook.}
In 12~years of IceCube data, we observe a slight excess over the background
expectation, but it is not significant after trials correction.
We set the strongest upper limits on a flux of
fractionally charged particles above the Cherenkov threshold in ice
($\beta > 0.76$) to date (cf. Figure~\ref{fig:result}).
Furthermore, this is the first analysis to consistently account for
absorption in the overburden material of the detector. A direct comparison
of the upper limit on the surface flux is only possible to space-based
measurements. An approximate calculation of the upper limit for earlier
experiments is added in Figure~\ref{fig:result_downgoing}, but given the
much more complicated geometry for experiments under a rugged mountain
surface compared to the flat ice above IceCube, this is subject to uncertainties
that are difficult to quantify. Additionally, the absorption calculation makes the
upper limits mass-dependent.

Future searches for fractionally charged particles with the IceCube Neutrino
Observatory can make use of the new faint particle trigger and filter
\cite{fpt_ichep}. Completely new possibilities are also expected with the recently completed
installation of the IceCube Upgrade.

\begin{acknowledgement}
The author acknowledges financial support by the German Federal Ministry of
Research, Technology and Space (support identifier 05A26PX1).
\end{acknowledgement}
\vspace{-1em}
\enlargethispage{1em}
%
\bibliography{poster} 
\end{document}